\pdfoutput=1
\documentclass[sigplan,10pt,nonacm]{acmart}
\setcopyright{none}

\usepackage{booktabs}
\usepackage{multirow}
\usepackage{xcolor}
\usepackage{tikz}
\usetikzlibrary{arrows.meta,positioning,fit,calc}
\usepackage{pgfplots}
\pgfplotsset{compat=1.18}
\usepackage{enumitem}
\usepackage{array}
\usepackage{algorithm}
\usepackage{algpseudocode}
\usepackage{listings}
\newsavebox{\fitwbox}
\newcommand{\fitw}[1]{\sbox{\fitwbox}{#1}\ifdim\wd\fitwbox>\linewidth\resizebox{\linewidth}{!}{\usebox{\fitwbox}}\else\usebox{\fitwbox}\fi}

\newcommand{\phead}[1]{\par\vspace{0pt plus 2pt}\noindent\hspace*{\parindent}\textbf{#1}: \ignorespaces}
\definecolor{pykw}{HTML}{0000FF}\definecolor{pystr}{HTML}{A31515}\definecolor{pycom}{HTML}{008000}
\definecolor{pymod}{HTML}{267F99}\definecolor{pyfn}{HTML}{795E26}
\newcommand{\name}{\textsc{Tailor}}
\newcommand{\base}{\textsc{Baseline}}
\makeatletter
\newcommand{\optprefix}{O}
\newcommand{\optsuf}[1]{\@ifundefined{optdep@#1}{}{-D}}
\@namedef{optdep@layout}{}\@namedef{optdep@div}{}\@namedef{optdep@grid}{}\@namedef{optdep@cta}{}
\@namedef{optdep@8}{}\@namedef{optdep@6}{}\@namedef{optdep@7}{}\@namedef{optdep@9}{}
\newcommand{\optnum}[1]{\@nameuse{optno@#1}}
\newcommand{\setopt}[2]{\@namedef{optno@#1}{#2}}
\setopt{row}{1}\setopt{eager}{2}\setopt{layout}{3}\setopt{tensor}{4}\setopt{fdot}{5}\setopt{special}{6}\setopt{copy}{7}\setopt{div}{8}
\setopt{mask}{9}\setopt{addr}{10}\setopt{half}{11}\setopt{sched}{12}\setopt{gep}{13}\setopt{bar}{14}\setopt{grid}{15}\setopt{cta}{16}
\setopt{1}{\optnum{tensor}}\setopt{2}{\optnum{special}}\setopt{3}{\optnum{copy}}\setopt{4}{\optnum{row}}\setopt{5}{\optnum{eager}}
\setopt{6}{\optnum{div}}\setopt{7}{\optnum{grid}}\setopt{8}{\optnum{layout}}\setopt{9}{\optnum{cta}}
\DeclareRobustCommand{\opt}[1]{\texorpdfstring{\textsf{\optprefix\optnum{#1}\optsuf{#1}}}{\optprefix\optnum{#1}}}

\makeatother
\newcommand{\vortex}{Vortex}
\newcommand{\cupbop}{CuPBoP}
\newcommand{\simx}{SimX}
\newcommand{\vxblas}{\texttt{libvxblas}}
\newcommand{\pass}[1]{\texttt{#1}}
\makeatletter
\newcommand{\setlvl}[2]{\@namedef{lvlno@#1}{#2}}
\setlvl{disp}{1}\setlvl{tri}{2}\setlvl{llvm}{3}\setlvl{launch}{4}\setlvl{1}{2}\setlvl{2}{3}\setlvl{3}{1}\setlvl{4}{4}
\DeclareRobustCommand{\layer}[1]{\texorpdfstring{\texttt{L\@nameuse{lvlno@#1}}}{L\@nameuse{lvlno@#1}}}
\makeatother

\setcopyright{none}
\renewcommand\footnotetextcopyrightpermission[1]{}
\begin{document}

\title{\textsc{Tailor}: Compiling Triton and PyTorch for a Configurable Open GPU}
\author{Chihyo Ahn}
\affiliation{\institution{Georgia Institute of Technology}\city{Atlanta}\state{GA}\country{USA}}
\author{Shinnung Jeong}
\affiliation{\institution{Georgia Institute of Technology}\city{Atlanta}\state{GA}\country{USA}}
\author{Hyesoon Kim}
\affiliation{\institution{Georgia Institute of Technology}\city{Atlanta}\state{GA}\country{USA}}

\begin{abstract}

Supporting machine learning (ML) frameworks on configurable open GPUs entails substantial compiler development and maintenance costs because hardware-specific implementation decisions span multiple levels of abstraction. Reusing existing ML compiler pipelines can reduce these costs, but their decisions for commercial GPUs may be invalid or suboptimal for a given open GPU configuration.

We present \name{}, a compilation framework that extends VOLT to support unmodified Triton and PyTorch on \vortex{}. The key question is where and how to revise existing lowering decisions for a given hardware configuration. Our insight is that many hardware-specific decisions can be revised by rewriting the generated code while preserving the existing lowering stages and their optimizations. Guided by this insight, \name{} selectively adapts the lowering at four layers and determines when to apply configuration-dependent optimizations. \name{} runs KernelBench and five LLMs without CPU fallback and, on a cycle-level simulator, achieves a geometric-mean speedup of 3.7× over legalization alone on Triton kernels and speeds up LLM decoding by 1.19--1.34×. Where \name{} computes whether to apply an optimization, its choice is within 4.2\% of the best measured option.
\end{abstract}
\maketitle

\section{Introduction}
\label{sec:intro}

In GPU-accelerated artificial intelligence (AI) and machine learning (ML) workloads, identical computations can exhibit vastly different performance depending on their kernel implementations~\cite{ragankelley2013halide,chen2018autotvm,zheng2020ansor,dao2022flashattention}. For example, execution time of general matrix multiplication (GEMM) can vary with the tiling strategy, the mapping of computations to threads, and the choice of hardware intrinsics. To generate efficient GPU code, a compiler must make appropriate implementation choices when lowering operators to GPU assembly.

Since these implementation choices span multiple levels of abstraction, many ML compiler frameworks~\cite{lattner2021mlir,chen2018tvm,roesch2018relay,rotem2018glow,xla,tillet2019triton,ansel2024pytorch2,mltriton2025} adopt progressive lowering, a compilation strategy that translates high-level operations into low-level code through a series of intermediate representations at the graph, tile, thread, and virtual instruction set architecture (ISA) levels. For example, an ML model can be written at the graph level in PyTorch~\cite{ansel2024pytorch2}, and its operators can be lowered to kernels expressed at the tile level in Triton~\cite{tillet2019triton}. The Triton compiler assigns the elements of each tile to GPU threads and lowers the resulting thread-level code to virtual ISA code, which is then compiled into GPU assembly. Throughout this process, the compiler makes implementation decisions based on the target GPU architecture, and these decisions determine how subsequent lowering stages generate code.

Therefore, supporting a new GPU architecture requires accounting for hardware-specific implementation choices at multiple levels of abstraction, which can entail substantial development and maintenance costs for open-source GPU projects. Keeping maintenance costs low is an important design goal of an open GPU software stack. VOLT~\cite{volt2026} reflects this goal in its design principles of maintainability, reusing existing compilers~\cite{han2022cupbop,pocl, lattner2004llvm} to compile thread-level programs to assembly for the \vortex{} open-source GPU~\cite{tine2021vortex}. In thread-level programs, many hardware-specific implementation choices are explicitly made by programmers. Extending this pipeline to graph-level ML models requires the compiler to make many of these choices. This task is further complicated by the highly configurable microarchitecture of \vortex{}, which allows users to vary core, warp, and lane counts, cache and memory sizes, and the availability of specialized units such as a tensor core unit (TCU). The compiler must therefore accommodate a wide range of hardware configurations while preserving the reusability and maintainability of the lowering pipeline. This challenge may help explain why recent studies~\cite{kim2025virgo,nada2025cooperative,machetti2025egpu} have explored ML applications on \vortex{} without a complete compiler pipeline from graph-level ML models to \vortex{} assembly. Without such a pipeline, users have to port kernels manually, which is difficult to scale across ML models and hardware configurations.

To reduce the development and maintenance costs of an ML compiler pipeline for configurable open GPUs, we present \name{}, a compilation framework that extends VOLT and its CUDA front-end, \cupbop{}~\cite{han2022cupbop}, to support unmodified Triton and PyTorch on \vortex{}. \name{} reuses the existing lowering stages of these frameworks for commercial GPUs and adapts them to different \vortex{} configurations through additional compiler passes and a BLAS library. This approach allows \name{} to retain existing optimizations, such as those for tensor operations and pipelined tile copies, without reimplementing the upper stages of the lowering pipeline.

The central challenge in reusing these lowering stages is that ML compilers make implementation decisions for commercial GPUs early in the lowering process: the warp width, the cooperative
thread array (CTA) and shared-memory sizes, the tensor instructions and the data layout are fixed before code generation.
\vortex{} differs from these GPUs in its architecture, and its configurations differ from one another. The question is at which layer of the lowering, and how, to change what it has fixed. It has three parts: (1) how to legalize the code that \vortex{} cannot execute, (2) how to optimize the code that executes but is slow, and (3) when an optimization pays off on a given configuration.
For (1) and (2), a change can regenerate the code from an upper layer, which keeps the layers below consistent but can lose what the existing lowering does well there, or rewrite the code that a lower layer generates, which keeps that lowering but must work within what it has fixed.

For example, an fp16 matrix product in Triton (\texttt{tl.dot}) shows that the answer differs from case to case. On 16 lanes, Triton's
code for 32-thread warps cannot execute; legalizing it at the thread level, by running two threads on each lane, takes
4.4$\times$ the cycles of code generated for 16 lanes (geomean over our 18 kernels), so \name{} selects compute
capability~70, for which Triton emits no 32-thread matrix instructions, and has Triton generate the kernel for 16 lanes
(\S\ref{sec:lvl-tri}). On 32 lanes, the code executes, but Triton's \texttt{mma.sync} computes a quarter of the tile of
\vortex{}'s WMMA (warp matrix multiply-accumulate); rather than write a new lowering of \texttt{tl.dot} in the GPU IR, which
would have to decide again where each element lives, \name{} keeps Triton's conversion and merges up to four
\texttt{mma.sync} into one WMMA in LLVM IR (\S\ref{sec:lvl-llvm}).

To address these challenges, \name{} follows three design principles. The first two say where and
how to change the lowering, for parts (1) and (2): \name{} selects among the lowerings that Triton already has before it
changes one; and when it changes one, it keeps a conversion that can be kept and rewrites the code that the conversion
generates, as with \texttt{mma.sync} on 32 lanes, and generates code at a higher layer only when there is nothing to keep,
as with 32-thread code on 16 lanes. The third says when, for part (3): where a few parameters of the configuration and the
launch decide whether an optimization pays off, \name{} computes it from a \emph{target description}, and elsewhere it
exposes a compiler flag. Following these principles, \name{} legalizes the code and applies optimizations at four layers of the
flow, from PyTorch's operator dispatch to the launch (\S\ref{sec:overview}).

We demonstrate \name{} on a cycle-level simulator and on an FPGA board, which agree in instruction counts and in the gains
that we measured on both. KernelBench~\cite{ouyang2025kernelbench} and five open LLMs run on \vortex{} without CPU fallback,
the LLMs also on the board. On the
simulator, 18 Triton kernels run 3.7$\times$ faster than with legalization alone (geomean), LLM decoding 1.19--1.34$\times$ faster, and the fp16 matrix product runs 1.14--1.37$\times$ faster than \vortex{}'s hand-written TCU kernel.
Where \name{} computes whether to apply an optimization, its choice stays within
4.2\% of the best option on softmax and TensorDescriptor matrix products, where the option of the existing lowering is up
to 41\% and 90\% slower.

This paper makes the following contributions:
\begin{itemize}[leftmargin=*,nosep]
\item Presents \name{}, which extends VOLT to run unmodified Triton and PyTorch on a configurable open GPU, without
  forking either framework, and the three design principles by which it places each change (\S\ref{sec:overview}).
\item Introduces, at the four layers of the flow, the capability selection, the legalization and the optimizations
  that adapt the existing lowering to \vortex{} (\S\ref{sec:lvl-disp}--\ref{sec:lvl-launch}), and the choice of the four
  configuration-dependent optimizations, computed from the target description for two and left as flags for two
  (\S\ref{sec:choose}).
\item Demonstrates that reusing the frameworks' lowering is both lightweight and sufficient, as about 3,900 lines of
  backend and plugin run KernelBench and five LLMs without CPU fallback on a cycle-level simulator, the LLMs also on an FPGA
  board, and that four of \name{}'s optimizations need a choice per configuration (\S\ref{sec:eval}).
\end{itemize}

\section{Background}
\label{sec:background}

\begin{figure}[t]
\centering
\includegraphics[width=0.9\columnwidth]{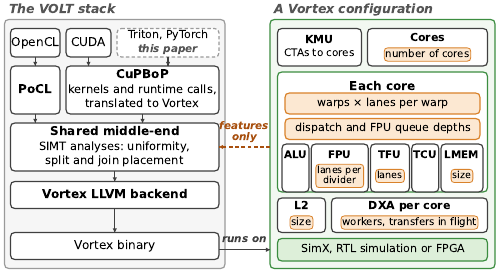}
\caption{VOLT and a \vortex{} configuration.}
\label{fig:vortexstack}
\vspace{-6pt}
\end{figure}

\subsection{Compiling PyTorch and Triton for a GPU}
\label{sec:bg-flow}

\begin{figure}[t]
\lstset{basicstyle=\ttfamily\fontsize{7.2}{8.6}\selectfont, numbers=none, xleftmargin=3pt, framexleftmargin=0pt, xrightmargin=3pt,
  aboveskip=0pt, belowskip=1pt, emph={torch,torch_vortex,Net,triton,tl}, emphstyle=\color{pymod},
  emph={[2]randn,to,load,store,arange,program_id,compile,add}, emphstyle={[2]\color{pyfn}}}
\newcommand{\usesub}[1]{\par\vspace{1pt}{\centering\scriptsize #1\par}\vspace{4pt}}
\begin{lstlisting}
@triton.jit
def add(a, b, c, B: tl.constexpr):
    i = tl.program_id(0) * B + tl.arange(0, B)
    tl.store(c + i, tl.load(a + i) + tl.load(b + i))
add[(n // 256,)](x, y, z, B=256)      # launched as written
\end{lstlisting}
\usesub{(a) A Triton kernel}
\begin{lstlisting}
import torch, torch_vortex            # registers the device
net = Net().to("vortex")
x = torch.randn(16, 256, device="vortex")
y = net(x)                            # operator by operator
\end{lstlisting}
\usesub{(b) PyTorch, eager mode}
\begin{lstlisting}
f = torch.compile(net)                # Inductor: Triton and BLAS
g = torch.compile(net, mode="max-autotune")
\end{lstlisting}
\usesub{(c) PyTorch, \texttt{torch.compile}, by default and with max-autotune}
\vspace{-6pt}
\caption{%
Triton and PyTorch on the \vortex{} device.}
\label{fig:use}
\end{figure}

At the graph level, PyTorch reaches the GPU in three ways (Figure~\ref{fig:use}). In eager mode, the
dispatcher sends each operator to a precompiled kernel of ATen, PyTorch's operator library, or a vendor library
(cuBLAS, cuDNN). Under \texttt{torch.compile}, Inductor generates Triton kernels, leaving matrix products and
convolutions to the libraries unless max-autotune generates them from Triton templates. A new device supplies
kernels and libraries through the reserved slot \texttt{PrivateUse1}; \name{} supports all three.

At the tile level, Triton~\cite{tillet2019triton} compiles a Python kernel through three IRs. Triton IR operates
on tensor tiles. Triton GPU IR assigns each tile's elements to a CTA's threads through layouts%
, with the
warp width, the number of warps and the shared-memory size as parameters. LLVM IR holds the thread-level code%
, the
program that each thread runs. Kernels compute matrix products with \texttt{tl.dot} and can pipeline tile loads through
tensor descriptors.

Triton's NVIDIA backend lowers the GPU IR for a chosen compute capability, which determines the instructions it may use,
and writes them as intrinsics and inline PTX, NVIDIA's virtual instruction set, which NVIDIA's assembler compiles for the GPU.
Each step of this progressive lowering~\cite{lattner2021mlir,chen2018tvm} fixes choices for the commercial GPU that later steps
take as given: operator dispatch (\layer{disp}) fixes which kernel runs an operator, the lowering to Triton GPU IR (\layer{tri}) the
warp width, the CTA and shared-memory sizes and the data layout, the conversion to LLVM IR (\layer{llvm}) the tensor instructions, and the launch
(\layer{launch}) leaves the placement of the CTAs to the hardware. \name{} changes these choices at these four layers
(\S\ref{sec:overview}).

\subsection{\vortex{}}
\label{sec:bg-vortex}

\vortex{}~\cite{tine2021vortex} is one of the most active open-source GPU projects based on RISC-V (Figure~\ref{fig:vortexstack}, right). Each core supports multiple warps, each with a thread mask and one hardware thread per \emph{lane}. \vortex{} uses split and join instructions for divergence management and hardware barriers for synchronization. In addition to an ALU and FPU, each core optionally includes a tensor core unit (TCU) for WMMA, a transcendental function unit (TFU) for exponentials, logarithms, and reciprocals, and a data-transfer accelerator (DXA) for asynchronous tile transfers between memory and banked local memory (LMEM), with completion signaled by a barrier. Each core has a dispatch queue and a separate FPU queue. Multiple lanes can share a divider, and cores share an L2 cache. A kernel management unit (KMU) dispatches CTAs to cores in grid order.

Since these hardware features are configurable, \vortex{} requires a \textbf{configuration} that specifies the values of its microarchitectural parameters, including the availability of the TCU, TFU, and DXA. The same configuration is used to build the cycle-level simulator (\simx{}), RTL, and FPGA bitstream. Figure~\ref{fig:vortexstack} highlights in orange the parameters that \name{} reads or that we vary in our evaluation.

\subsection{VOLT and \cupbop{}}
\label{sec:bg-volt}

VOLT~\cite{volt2026} is the open-source compiler of \vortex{}
(Figure~\ref{fig:vortexstack}, left).
Its OpenCL and CUDA front-ends%
, for programs written at the thread level,
share a middle-end holding the SIMT analyses, and the \vortex{} LLVM backend~\cite{lattner2004llvm} generates the binary.
For OpenCL and CUDA, configuration-dependent choices are written in the source%
: the program calls a unit's
instructions or not, and fixes its block sizes. VOLT therefore sees a configuration only through the build's
target flags for its enabled instruction-set extensions (dashed arrow). 

CUDA programs enter VOLT through \cupbop{}~\cite{han2022cupbop,ahn2025softcuda}, which translates their host code in
LLVM IR and their kernels in NVVM IR. \cupbop{} rewrites NVIDIA intrinsics and inline PTX into \vortex{} instructions and
runtime calls, maps a CTA's threads onto warps and lanes and its shared memory onto LMEM%
, and turns a kernel launch
into a KMU launch. Triton's LLVM IR therefore enters through \cupbop{} too, which \name{}
extends (\S\ref{sec:overview}).

\section{\name{} Overview}
\label{sec:overview}

\begin{figure}[t]
\centering
\includegraphics[width=0.85\columnwidth]{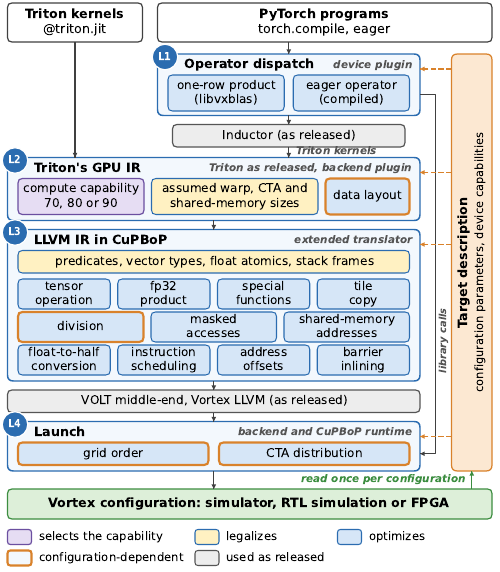}
\caption{Overview of \name{} at the four layers.}
\label{fig:overview}
\end{figure}

\name{} extends VOLT to support unmodified Triton and PyTorch on \vortex{} as shown in Figure~\ref{fig:overview}. \name{} reuses the existing lowering stages of these frameworks, including Triton's NVIDIA backend down to LLVM, and extends \cupbop{} with additional compiler passes. \name{} introduces three components: a Triton backend, a PyTorch device plugin, and a BLAS library (\vxblas{}). Together, these components enable \name{} to adapt the existing lowering to different \vortex{} configurations without modifying either framework.

As shown in Figure~\ref{fig:overview}, \name{} operates at four layers, each providing different information for legalization and optimization. At \layer{disp}, PyTorch's operator dispatch exposes the operator type and, for matrix multiplication, the operand dimensions. At \layer{tri}, Triton's GPU IR explicitly represents data layouts and parameterizes the warp width, the number of warps per CTA, and the shared-memory size. At \layer{llvm}, NVIDIA-specific instructions are represented as LLVM intrinsics and inline PTX. At \layer{launch}, the grid dimensions and operand sizes are available. We classify each optimization according to the layer at which the original implementation decision is made, whether by PyTorch's operator dispatch, the existing lowering, \cupbop{}'s translation, or the kernel launch. Two optimizations classified under \layer{launch} require kernel transformations at \layer{llvm}, as indicated by $\ddagger$ in Table~\ref{tab:opts}.
At these layers, \name{} \emph{selects} the compute capability (Table~\ref{tab:cap}),
\emph{legalizes} code that \vortex{} cannot execute (Table~\ref{tab:hard}), and \emph{optimizes} code that executes but is slow. 
While legalization is necessary for correctness, both legalization and optimization can be performed at different layers, with different implications for performance and compiler reusability (\S\ref{sec:lvl-tri}).
Optimizations are optional and preserve the program's computational results, subject to rounding differences (\S\ref{sec:eval-setup}).

\begin{table*}[t]
\centering
\caption{Optimizations by layer \protect(\layer{disp} dispatch, \layer{tri} Triton GPU IR, \layer{llvm} LLVM IR, \layer{launch} launch) and when they apply.}
\label{tab:opts}\label{tab:assumptions}\label{tab:passes}
\footnotesize
\setlength{\tabcolsep}{3pt}
\setlength{\aboverulesep}{0pt}\setlength{\belowrulesep}{0pt}
\providecommand{\Tst}{\rule{0pt}{2.4ex}}\providecommand{\Bst}{\rule[-0.9ex]{0pt}{0pt}}
\fitw{\begin{tabular}{@{}c|l>{\raggedright}p{0.205\textwidth}>{\raggedright}p{0.25\textwidth}>{\raggedright\arraybackslash}p{0.285\textwidth}@{}}
\toprule
\Tst\Bst & \textbf{Optimization} & \textbf{\base{} option} & \textbf{\name{}} & \textbf{Applies when} \\
\midrule
\multirow{2}{*}{\layer{disp}} & \Tst\textbf{\opt{row}} one-row product & a SIMT GEMV & a TCU tile (\vxblas{}) & fp16 or bf16 row or column; a TCU \\
 & \Bst\textbf{\opt{eager}} eager operator & the CPU & compiled by Inductor, cached & Inductor lowers the operator \\
\midrule
\layer{tri} & \Tst\Bst\textbf{\opt{layout}} data layout & 128-bit vectors & one word per lane (scalar layout) & blocked layouts; a flag, on by default \\
\midrule
\multirow{12}{*}{\layer{llvm}} & \Tst\textbf{\opt{tensor}} tensor operation & one WMMA per \texttt{mma.sync} & up to four per WMMA (\pass{lo-mma}) & fp16 or bf16; 32 lanes and a TCU \\
 & \textbf{\opt{fdot}} fp32 product & all loads first, chains one by one & register-sized chain groups (\pass{lo-dot}) & fp32 \texttt{tl.dot} exceeding the registers \\
 & \textbf{\opt{special}} special functions & software routines & TFU instructions (TFU lowering) & a TFU \\
 &  & subnormal scaling & removed (\pass{lo-ex2})\textsuperscript{a,r} & a TFU; no lane needs it \\
 & \textbf{\opt{copy}} tile copy & emulated \texttt{mbarrier} protocol & one DXA issue and wait (\pass{tma-direct}) & 32 lanes, a DXA; uniform control flow \\
 & \textbf{\opt{div}} division & \texttt{fdiv} & multiply by reciprocal (\pass{lo-fdiv})\textsuperscript{a,r} & normal reciprocal; computed: FPU, dividers \\
 & \textbf{\opt{mask}} masked accesses & a branch per access & one branch per run (\pass{lo-tmask})\textsuperscript{a,r} & every predicate of the run holds \\
 & \textbf{\opt{addr}} shared-memory addresses & an address register per access & one per group (\pass{lo-saddr})\textsuperscript{b} & addresses a constant distance apart \\
 & \textbf{\opt{half}} float-to-half conversion & a software routine & integer operations (\pass{lo-f16})\textsuperscript{r} & zeros or values rounding to normal halves \\
 & \textbf{\opt{sched}} instruction scheduling & the order of the translation & a list schedule (\pass{lo-sched}) & a spilling block; kept if it spills less \\
 & \textbf{\opt{gep}} address offsets & an address register per element & one base, immediate offsets (\pass{lo-gep})\textsuperscript{a} & a constant offset in a sign-extended index \\
 & \Bst\textbf{\opt{bar}} barrier inlining & a call per CTA barrier & the barrier instruction & a CTA barrier \\
\midrule
\multirow{2}{*}{\layer{launch}} & \Tst\textbf{\opt{grid}} grid order$^{\ddagger}$ & rows as launched & groups of $R$ rows (\pass{grid-order}) & TensorDescriptor kernels; $R$ from L2 size \\
 & \Bst\textbf{\opt{cta}} CTA distribution$^{\ddagger}$ & by the KMU & by a loop in the kernel (CTA loop) & a flag, off by default \\
\bottomrule
\multicolumn{5}{@{}l@{}}{\rule{0pt}{2.2ex}\textsuperscript{a}\,Without \texttt{tl.dot} only.\ \ \textsuperscript{b}\,With \texttt{tl.dot} only.\ \ \textsuperscript{r}\,Guarded at run time; others checked at compile time.\ \ \texttt{-D}: configuration-dependent (\S\ref{sec:choose}).\ \ $^\ddagger$\,Applied by a pass at \layer{llvm}.} \\
\end{tabular}}
\end{table*}

\begin{table}[t]
\centering
\caption{Compute capability that \name{} selects.}
\label{tab:cap}
\footnotesize
\setlength{\tabcolsep}{3pt}
\begin{tabular}{@{}lcll@{}}
\toprule
\textbf{Lanes, kernel} & \textbf{Cap.} & \textbf{Triton emits} & \textbf{\name{} then} \\
\midrule
32 & 80 & \texttt{mma.sync} & merges them (\opt{tensor}) \\
32, descriptor, DXA & 90 & TMA, \texttt{mma.sync}$^a$ & DXA transfers (\opt{copy}) \\
fewer than 32 & 70 & no 32-thread matrix code & 16-lane WMMA \\
\bottomrule
\end{tabular}
{\par\raggedright\scriptsize $^a$ \name{} turns off Triton's \texttt{wgmma} lowering (\texttt{DISABLE\_MMA\_V3}), so that \texttt{tl.dot} reaches the TCU through \opt{tensor} as at 80.\par}
\end{table}

\begin{table*}[t]
\centering
\caption{Legalized assumptions of the existing lowering.}
\label{tab:hard}
\footnotesize
\setlength{\tabcolsep}{3pt}
\begin{tabular}{@{}>{\raggedright}p{0.235\textwidth}>{\raggedright}p{0.355\textwidth}>{\raggedright\arraybackslash}p{0.375\textwidth}@{}}
\toprule
\textbf{The lowering assumes} & \textbf{On \vortex{}} & \textbf{\name{}} \\
\midrule
\multicolumn{3}{@{}l}{\textbf{Configuration parameters (\layer{tri} Triton GPU IR)}} \\
a warp of 32 threads & fewer lanes per warp: a shuffle crosses hardware warps, translation stops & generates the kernel for the lane count; fp16 \texttt{tl.dot} uses the 16-lane WMMA \\
a CTA of up to 32 warps & fewer warps per core: a larger CTA cannot launch & limits \texttt{num\_warps} to a core's warps \\
up to 228\,KB of shared memory & 64\,KB of LMEM per core & reports the size, so that Triton drops what does not fit \\
\midrule
\multicolumn{3}{@{}l}{\textbf{Instruction set and stack (\layer{llvm} LLVM IR in \cupbop{})}} \\
a per-thread predicate per access & one thread mask per warp & a branch with split and join \\
packed and vector types & not selectable by the RISC-V backend & scalarized \\
a float atomic instruction & none; a retry loop can diverge within a warp & an update serialized over the lanes \\
a frame within the thread's stack & a fixed stack per lane, which a large frame overflows & a larger stack in device memory \\
\bottomrule
\end{tabular}
\end{table*}

\name{} follows three \textbf{design principles} to determine where and how to adapt the existing lowering for both legalization and optimization.
\begin{enumerate}[leftmargin=*,nosep]
\item \emph{Reuse existing lowerings.} \name{} selects an existing lowering suitable for the target configuration whenever possible (the compute capability, \S\ref{sec:lvl-tri}).
\item \emph{Preserve existing conversions.} \name{} rewrites the code generated by existing conversions and modifies lowering decisions at a higher layer only when necessary (\opt{tensor} on 32 lanes, \S\ref{sec:lvl-llvm}; 16 lanes, \S\ref{sec:lvl-tri}).
\item \emph{Specialize optimizations per configuration.} \name{} determines whether to apply configuration-dependent optimizations based on the target description and otherwise exposes a \emph{compiler flag}, whose default the user can change (\S\ref{sec:choose}).
\end{enumerate}

Table~\ref{tab:opts} lists the optimizations of \name{}. An optimization's \base{} option is what the existing lowering does in its place once legalized; \base{} (\S\ref{sec:eval-setup}) keeps all of them. The optimizations ending in \texttt{-D} are \emph{configuration-dependent} because which option is faster depends on the configuration (\S\ref{sec:choose}). The others showed no such dependence where swept (\S\ref{sec:eval-heldout}) and apply wherever their conditions hold.

To specialize the existing lowering for each \vortex{} configuration, \name{} uses a target description (Figure~\ref{fig:overview}, right) that contains the microarchitectural configuration parameters and device capabilities reported by the \vortex{} runtime. \name{} uses this information to select the compute capability, legalize code, and determine which optimizations to apply. Triton's cache key includes every configuration-dependent setting, so binaries are never reused across configurations.

\section{\texorpdfstring{\name{} at Each Layer}{Tailor at Each Layer}}
\label{sec:decisions}

\subsection{\texorpdfstring{Graph-level operator dispatch (\layer{disp})}{Operator dispatch (L1)}}
\label{sec:lvl-disp}\label{sec:dec-fixed}

PyTorch's dispatch sends each operator call to a library, a device kernel or the CPU; two of its choices work differently on \vortex{} than on an NVIDIA GPU.

\textbf{\opt{row} One-row product}\label{sec:dec-lib}: 
Outside the TCU, \vortex{} has no half-precision instructions, so a SIMT kernel converts each fp16 weight in software. PyTorch sends a product with a single row or column to a GEMV kernel, which is bound by memory bandwidth on an NVIDIA GPU but, for this reason, by instruction issue on \vortex{}; \vxblas{} computes such a product on the TCU instead, as a tile with one row of data and 15 rows of zeros
(\S\ref{sec:eval-ablation}).

\textbf{\opt{eager} Eager operator}\label{sec:dec-eager}: When an eager operator has no device kernel, \base{} runs it on the CPU; \name{} instead compiles it as a one-operator graph through Inductor, Triton and \cupbop{} and caches the kernel. Random-number generation, operators with data-dependent output shapes and operators without an Inductor lowering fall back to the CPU.

\subsection{\texorpdfstring{Triton GPU IR (\layer{tri})}{Triton GPU IR (L2)}}
\label{sec:lvl-tri}

\hspace*{\parindent}\textbf{Legalization}\label{sec:fail}: Three rows of Table~\ref{tab:hard} concern configuration parameters that Triton's GPU IR still exposes, so \name{} legalizes the code that relies on them there.
\begin{itemize}[leftmargin=2\parindent,nosep]
\item \emph{Lane count.} Triton's NVIDIA backend writes a warp width of 32 into the layouts, shuffles and lane indices of the GPU IR, into the warp index and into a kernel's thread count; \name{} sets them from the configuration. With fewer than 32 lanes, an fp32 \texttt{tl.dot} takes Triton's FMA path, and for an fp16 \texttt{tl.dot} \name{} rewrites the operand layouts for \vortex{}'s 16-lane WMMA, without which it does not compile.
\item \emph{CTA size.} Because all threads of a CTA reside on one core, one per lane, \name{} limits a CTA to the warps of one core: a \texttt{num\_warps} that a core cannot hold is lowered to the largest power of two that fits, which does not change what the kernel computes.
\item \emph{Shared memory.} \name{} reports the LMEM size as the device's shared memory, so that Triton drops the tile configurations that do not fit.
\end{itemize}
\noindent\hspace*{\parindent}Legalizing at \layer{llvm} instead would run Triton's 32-thread code with two threads on each lane, which takes 4.4$\times$ the cycles of the code generated for 16 lanes (geomean, 18 kernels).

\textbf{Compute capability}: \name{} selects the compute capability that Triton's NVIDIA backend targets, and with
it one of Triton's existing lowerings, per configuration and kernel (Table~\ref{tab:cap}); it thus maps \vortex{} to no single GPU
generation.

\textbf{\opt{layout} Data layout}\label{sec:config-scalar}\label{sec:dec-layout}: Triton's coalescing pass gives each thread the widest vector that the alignment allows, 128 bits; on \vortex{} the vector becomes four 32-bit loads whose lanes are 16 bytes apart, which multiplies cache requests. The \emph{scalar layout}, in which a lane holds one 32-bit word along the contiguous axis, saves these requests at the cost of instructions, so which layout is faster depends on the configuration and the kernel (\S\ref{sec:eval-heldout}). \name{} rewrites each blocked layout of the GPU IR into the scalar layout; the flag is on by default.

\begin{figure}[t]
\definecolor{polblue}{HTML}{257DE0}
\lstset{language=, basicstyle=\ttfamily\fontsize{7.2}{8.6}\selectfont, numbers=none, xleftmargin=3pt, framexleftmargin=0pt,
  xrightmargin=3pt, aboveskip=0pt, belowskip=1pt, morecomment=[l]{;}, commentstyle=\color{pycom},
  moredelim=[is][\color{polblue}]{`}{`}, moredelim=[is][\color{pyfn}]{!}{!}}
\newcommand{\lommasub}[1]{\par\vspace{1pt}{\centering\scriptsize #1\par}\vspace{4pt}}
\begin{lstlisting}
`%m0` = call !@llvm.nvvm.mma.m16n8k16.row.col.f32.f32!(A0, B0, `C0`)
%m1 = call !@llvm.nvvm.mma.m16n8k16.row.col.f32.f32!(A0, B1, C1)
`%m2` = call !@llvm.nvvm.mma.m16n8k16.row.col.f32.f32!(A1, B2, `%m0`)
%m3 = call !@llvm.nvvm.mma.m16n8k16.row.col.f32.f32!(A1, B3, %m1)
\end{lstlisting}
\lommasub{(a) Matched: two $n$ halves share A; each chains its accumulator over two $k$ steps}
\begin{lstlisting}
%w = call !@lo.wmma!(ptr %lo.frag,     ; before the loop latch's br
  A0[0], A0[2], A1[0], A1[2], A0[1], A0[3], A1[1], A1[3],
  B0[0], B1[0], B0[1], B1[1], B2[0], B3[0], B2[1], B3[1],
  `C0[0]`, `C0[1]`, C1[0], C1[1], `C0[2]`, `C0[3]`, C1[2], C1[3])
`%m2` = extractvalue %w, 0 1 4 5   %m3 = extractvalue %w, 2 3 6 7
\end{lstlisting}
\lommasub{(b) Emitted: one m16n16k32 WMMA, its 24 operands in fragment-register order}
\vspace{-6pt}
\caption{What \pass{lo-mma} matches and what it emits.}
\label{fig:lomma}
\end{figure}

\subsection{\texorpdfstring{LLVM IR in \cupbop{} (\layer{llvm})}{LLVM IR in CuPBoP (L3)}}
\label{sec:lvl-llvm}

Triton's LLVM IR, with NVVM intrinsics and inline PTX, has the form of the CUDA kernels that \cupbop{} translates (\S\ref{sec:bg-volt}), so \name{} adds its passes to that translation and uses the \vortex{} LLVM as released.

\textbf{Legalization}:
Unlike the three rows above, the other four rows of Table~\ref{tab:hard} concern the instruction set and the stack, so they are the same on every configuration. They first appear in the LLVM IR that Triton's conversion emits, as predicated accesses, vector types, float atomics and stack frames, and \name{} legalizes them there.

\textbf{\opt{tensor} Tensor operation}\label{sec:dec-instr}: Triton emits an m16n8k16 \texttt{mma.sync} for
\texttt{tl.dot}, whereas \vortex{}'s 32-lane WMMA computes an m16n16k32 tile, four times as large, in another column
order, so lowering each \texttt{mma.sync} by itself leaves three quarters of every tile empty and adds 16 shuffles per
operation. The pass \pass{lo-mma} instead merges up to four \texttt{mma.sync}, the two $n$ halves that share A over two
$k$ steps, into one WMMA (Figure~\ref{fig:lomma}). \pass{lo-mma} works at \layer{llvm}, on the \texttt{mma.sync} that Triton's conversion of the GPU IR emits; using \vortex{}'s tile at \layer{tri} would need a new conversion of \texttt{tl.dot} (\S\ref{sec:overview}, principle 2).
A group is formed only where one WMMA can replace its members: the intermediate accumulators have no other use and, from
the first member's block to the last, each block dominates the next, is post-dominated by it and lies in the same
innermost loop. The WMMA is placed at or after the last member, and a group that cannot be placed is split.

\textbf{\opt{fdot} fp32 product}\label{sec:dec-fdot}: Where \texttt{tl.dot} does not reach the TCU, as for fp32
inputs, Triton's FMA lowering holds more values than a thread has registers, and they spill: on the 64$\times$64$\times$32 tile with
four warps, a thread holds 384 operands and 32 accumulators against 32 float registers. \pass{lo-dot} splits the accumulators' FMA
chains into groups whose accumulators and operands of one $k$ step fit 26 float registers, computes each group with $k$
outermost, and reloads an operand from shared memory in each group that reads it, safe since no write intervenes; a dot
that fits is left as Triton emits it.

\textbf{\opt{special} Special functions}: \base{} calls a software routine on every lane for \texttt{ex2},
\texttt{lg2}, reciprocals and reciprocal square roots, whereas the TFU computes each function in one instruction;
\name{} lowers them to TFU instructions.
The translation scales around \texttt{ex2}, \texttt{lg2} and \texttt{rsqrt} to handle subnormal values as PTX requires,
at the cost of a branch per value; the pass \pass{lo-ex2} tests a group of values once at run time and drops the scaling when no
lane needs it.

\textbf{\opt{copy} Tile copy}\label{sec:dec-async}: In Triton's TensorDescriptor kernels, one elected thread arms an
\texttt{mbarrier} and issues a copy through the tensor memory accelerator (TMA), and every thread polls the barrier's phase. \base{} emulates each instruction, so the
\texttt{mbarrier} becomes an LMEM word that the threads poll besides the DXA's own completion barrier. \pass{tma-direct} replaces
the pattern with one DXA transfer from the CTA's first warp and one wait on that completion barrier. It requires every
\texttt{mbarrier} and TMA instruction of the kernel to belong to the pattern, in uniform control flow, so that every warp passes the
same waits in the same order and none returns before the copy has landed.

\textbf{\opt{div} Division}\label{sec:config-fdiv}: \pass{lo-fdiv} rewrites divisions by a common divisor into
multiplications by one reciprocal, keeping the divisions where the divisor's exponent makes the reciprocal
not a normal number. It adds about ten instructions per warp and saves the divisions, so it pays off only where a division is expensive
(Table~\ref{tab:fdiv}): it does not pay off with an FPU queue of 8 and a divider per lane, as in the main configuration of our evaluation
(Table~\ref{tab:configs}), and mostly pays off with a queue of 2 or with one divider per 16 lanes.
Sharing dividers frees FPGA logic for other units: one divider per 16 lanes instead of one per 4 lowers the share of the AMD Alveo
U50's lookup tables (LUTs) in use from 79.7\% to 73.7\%. \name{} therefore applies
\pass{lo-fdiv} when the FPU queue holds at most two entries or a divider serves at least 16 lanes
(Algorithm~\ref{alg:decisions}, line~2).

\textbf{\opt{mask}--\opt{bar}}:\label{sec:passes} Six optimizations remove costs that the translation leaves in
Triton's code (Table~\ref{tab:opts}). \pass{lo-tmask} (\opt{mask}) merges a run of masked accesses, each legalized as a branch with
split and join, under one branch for the lanes on which every predicate holds; \pass{lo-saddr} (\opt{addr}) gives shared-memory
accesses a constant distance apart one address register and immediate offsets; \pass{lo-f16} (\opt{half}) converts float to half
with integer operations when the values are zeros or round to normal halves; \pass{lo-sched} (\opt{sched}) reorders a block whose
live values exceed the registers with a list scheduler; \pass{lo-gep} (\opt{gep}) moves constant offsets out of sign-extended
indices, so that the elements of a thread's tensor share a base register; and barrier inlining (\opt{bar}) replaces the runtime
call for a CTA barrier with the barrier instruction. \opt{mask} and \opt{half} check their conditions at run time and otherwise run
the original code.

\textbf{Remaining passes}: The FMA contraction that Triton requests from NVIDIA's assembler, uniform-branch
marks, \pass{lo-fpext}, which converts half to float with integer operations, and four smaller settings of the translator and the
backend stay below the criterion of \S\ref{sec:eval-setup}.

\begin{algorithm}[!ht]
\caption{Configuration-dependent optimizations.}
\label{alg:decisions}
\footnotesize
\begin{algorithmic}[1]
\Statex \textbf{Once per configuration} $C$
\State $P \gets$ device capabilities and parameters of $C$ \Comment{target description}
\State \opt{div}: \pass{lo-fdiv} $\gets$ $P.\mathit{FPUqueue} \le 2$ \textbf{or} $P.\mathit{lanesPerDivider} \ge 16$ \Comment{\layer{llvm}}
\Statex \textbf{For each kernel} $K$, at compile time
\State \opt{layout}: data layout $\gets$ one word per lane \Comment{flag, \layer{tri}}
\State \opt{cta}: CTA distribution $\gets$ by the KMU \Comment{flag, \layer{launch}}
\Statex \textbf{For each launch} of $K$, at run time; $T$: its tensor descriptors
\State $s \gets \max_{t \in T} \mathit{size}(t)$;\ \ $p \gets \max_{t \in T} \mathit{panel}(t)$ \Comment{0 if $T = \emptyset$}
\State \textbf{if} $P.\mathit{L2cache} = 0$ \textbf{or} $s \le P.\mathit{L2cache}$ \textbf{or} $\mathit{stages}(K) > 2$ \textbf{then} $R \gets 0$
\State \textbf{else if} $8p \le P.\mathit{L2cache}/2$ \textbf{then} $R \gets 8$ \textbf{else} $R \gets 4$ \Comment{\opt{grid}, \layer{launch}}
\end{algorithmic}
\end{algorithm}

\subsection{\texorpdfstring{Launch (\layer{launch})}{Launch (L4)}}
\label{sec:lvl-launch}

\name{} changes two launch decisions, the grid order (\opt{grid}) and the CTA distribution (\opt{cta}); as the KMU (\S\ref{sec:bg-vortex}) stays unchanged, passes at \layer{llvm} rewrite the kernel (Table~\ref{tab:opts}, $\ddagger$).

\begin{figure}[h]
\centering
\includegraphics[width=\columnwidth]{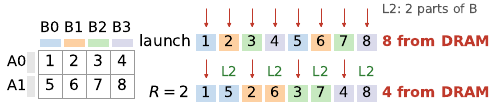}
\caption{Reads of B under two grid orders (\opt{grid}).}
\label{fig:gridorder}
\end{figure}

\textbf{\opt{grid} Grid order}\label{sec:config-grid}: One grid row of a matrix product reads all of B (Figure~\ref{fig:gridorder}). When B exceeds the L2, launch order reloads it from DRAM for every row, whereas walking the grid in groups of $R$ rows reads each part of B once per group. The pass \pass{grid-order} rewrites a kernel's block indices to walk groups of $R$ rows ($R{=}0$ keeps the launch order), so that, unlike a swizzle in the source~\cite{cutlass,tritonmatmul}, one binary serves every $R$. \name{} computes $R$ at each launch from the operand sizes in a TensorDescriptor kernel's descriptors (Algorithm~\ref{alg:decisions}, lines~5--7): the operand parts that a group reads must stay cached, and $R{=}0$ is kept where the largest operand fits in the cache or the tile copies are deeply pipelined.

\textbf{\opt{cta} CTA distribution}\label{sec:config-cta}\label{sec:dec-sched}: The KMU dispatches each CTA to the nearest ready core, so when the CTAs outnumber what the cores hold at once, the last ones go to whichever core frees a slot first: on the two-core main configuration, 16 attention CTAs split 9:7 in 6 of 8 code placements (10:6 and 8:8 in one each), and a 9:7 run takes 24\% more cycles than an 8:8 one. A kernel loop, the \emph{CTA loop}, redistributes the CTAs evenly, but whether it pays off depends on the core count and the kernel (\S\ref{sec:eval-heldout}), whose launch-invariant values spill across the loop; the flag is off by default.

\subsection{\texorpdfstring{Choice per configuration}{Choice per configuration}}
\label{sec:choose}\label{sec:config}

\name{} computes the options of division (\opt{div}) and grid order (\opt{grid}) from parameters of the configuration and the launch (Algorithm~\ref{alg:decisions}); for data layout (\opt{layout}) and CTA distribution (\opt{cta}), the faster option also depends on the kernel, and \name{} leaves a flag.

\begin{table}[t]
\centering
\caption{Configurations, software and workloads.}
\label{tab:configs}
\scriptsize
\setlength{\tabcolsep}{4pt}
\begin{tabular}{@{}>{\raggedright}p{2.35cm}>{\raggedright\arraybackslash}p{5.7cm}@{}}
\toprule
\multicolumn{2}{@{}l@{}}{\setlength{\tabcolsep}{2.8pt}\begin{tabular}{@{}lllllll@{}}
\textbf{Configurations} & \textbf{Main} & \textbf{Sweep} & \textbf{Board} & \textbf{\opt{div}} & \textbf{\opt{grid}} & \textbf{\opt{cta}} \\
\emph{one varied; --: as Main} & \S\ref{sec:eval-coverage}--\ref{sec:eval-heldout} & \S\ref{sec:eval-coverage}--\ref{sec:eval-heldout} & \S\ref{sec:eval-coverage}--\ref{sec:fpga} & \S\ref{sec:eval-heldout} & \S\ref{sec:eval-heldout} & \S\ref{sec:eval-heldout} \\
\cmidrule(r){1-1}\cmidrule(lr){2-2}\cmidrule(lr){3-3}\cmidrule(lr){4-4}\cmidrule(lr){5-5}\cmidrule(lr){6-6}\cmidrule(l){7-7}
Cores & 2 & 1, 4 & 1 & 1, 4 & 4 & 3, 8, 4$^\ast$ \\
Warps per core & 16 & 8 & -- & -- & -- & 8$^\ast$ \\
Lanes per warp & 32 & 16 & 16 & -- & -- & 16 \\
Dispatch queue & 8 & 4 & -- & -- & -- & -- \\
FPU queue & 8 & 2, 4, 16 & --, 2 & 4 & -- & -- \\
Lanes per divider & 1 & 4, 16 & 16, 4, 1 & 4, 8, 16 & -- & -- \\
TFU lanes & 1 & 2, 4 & -- & -- & -- & -- \\
L2 cache & 1\,MB & -- & -- & -- & 4\,MB & -- \\
DXA workers & 1 & -- & -- & -- & 2 & -- \\
DXA transfers in flight & 8 & -- & -- & -- & 2, 32 & -- \\
\end{tabular}} \\
\addlinespace[2pt]
\multicolumn{2}{@{}l}{\textbf{Several parameters varied}} \\
Sweep & dispatch 4 with FPU 2; FPU 2 with 4 TFU lanes \\
Board, \opt{cta} & Board: first values the board configuration, others one at a time; \opt{cta}: $\ast$ together \\
\opt{div} & seven combinations of its column's values \\
Every configuration & RV64, TCU (fp16, bf16), 64\,KB LMEM per core, 32 DRAM channels \\
\midrule
\multicolumn{2}{@{}l}{\textbf{Software}} \\
\vortex{} & public commit \texttt{01d0ac7}; LLVM v3.0.1 (LLVM 20.1.8) \\
Other & Triton 3.9.0, PyTorch 2.15.0, \cupbop{} \\
\midrule
\multicolumn{2}{@{}l}{\textbf{Workloads}} \\
Triton kernels (18 kernel--size pairs) & attention (4 lengths, 256--2048); LayerNorm, softmax (3 widths, 1024--4096); matrix product, B row-major
or transposed (3 sizes, 256--1024); row reduction; vecadd \\
TD matmul & TensorDescriptor matrix products, six size--tile pairs (512--2048; 16$\times$16 to 64$\times$64 tiles) \\
KernelBench & levels 1 and 2 (200 problems), tensors of at most 32,768 elements; three modes \\
LLMs (5) & 135M--0.8B parameters; default \texttt{torch.compile} \\
Hand-written & publicly available tests of \vortex{} (Figure~\ref{fig:speedup}(b)) \\
\bottomrule
\end{tabular}
\end{table}

\section{Evaluation}
\label{sec:eval}

The evaluation answers four questions.
\textbf{Q1} (\S\ref{sec:eval-coverage})\textbf{:} Is the legalized code correct on every configuration, and do unmodified Triton and PyTorch run on
\vortex{} without CPU fallback?
\textbf{Q2} (\S\ref{sec:eval-ablation})\textbf{:} How much faster is \name{}'s code than \base{} and than hand-written kernels, and what does each optimization
contribute?
\textbf{Q3} (\S\ref{sec:eval-heldout})\textbf{:} Which optimizations depend on the configuration, and where \name{} computes the option, is it the faster one?
\textbf{Q4} (\S\ref{sec:fpga})\textbf{:} Do the same binaries behave on FPGA hardware as in simulation?

\subsection{Setup}
\label{sec:eval-setup}

All measurements use Table~\ref{tab:configs}'s software, configurations and workloads. The sweep varies the main configuration one or two parameters at a time, the board configuration fits our FPGA, and the last three columns add configurations that test \opt{div}, \opt{grid} and \opt{cta} (\S\ref{sec:eval-heldout}). Our 18 Triton kernels adapt
LayerNorm and attention from Triton's tutorials; KernelBench~\cite{ouyang2025kernelbench}
uses reduced tensors to bound simulation time.

\textbf{\base{}}: Our evaluation's reference is the existing lowering with \name{}'s capability selection and
legalization but none of Table~\ref{tab:opts}'s optimizations or \S\ref{sec:lvl-llvm}'s remaining passes and settings.
The comparison with \base{} therefore isolates the optimizations.
VOLT does not yet accept Triton or PyTorch, so \base{} is our own construction.

\phead{Lines of code} \name{}'s passes in \cupbop{} take 4,274 lines, its Triton backend 2,154, its PyTorch plugin 1,735 (about 3,900 with the backend) and its BLAS library 1,234.

\phead{Method} Every result on a Triton kernel is a mean over \textit{eight code placements (0 to 14 no-ops)}, because
instruction-cache and bank alignment move a kernel's cycles (median 2.2\%, up to 30\%), as on CPUs~\cite{mytkowicz2009wrongdata,curtsinger2013stabilizer}%
. A difference below 0.5\% or within the
95\% confidence interval of the per-placement ratio is noise. Every run is checked against a CPU reference, since some optimizations can change the rounding: \pass{lo-mma}, the FMA contraction, the TFU lowering and the scalar layout, and the one-row product and a compiled eager operator use different kernels from \base{}'s; the others leave every value unchanged, and \pass{lo-fdiv} stays within the 2\,ulp that Triton's division allows. A \emph{cell} is one kernel at one size on one configuration.
\phead{Listed optimizations} An optimization is listed in Table~\ref{tab:opts} if disabling it alone slows the 18 Triton kernels by more than 1.1\% (geomean) or, where it does not act on them, another workload or configuration beyond noise; each remaining pass of \S\ref{sec:lvl-llvm} changes them by at most 1.1\%. The candidates came from the existing flow's choices for the commercial GPU and from profiles of \base{} on whole programs.

\phead{The sweep} To find which settings depend on the configuration, we flip ten settings one at a time
from \name{}'s choices on the 18 kernels and 19 configurations: seven optimizations (\opt{layout}, \opt{special}, \opt{div}, \opt{half},
\opt{sched}, \opt{bar}, \opt{cta}), the pass \pass{lo-ex2} of \opt{special} on its own, and two of the remaining passes (FMA contraction
and uniform-branch marks).

\subsection{Q1: Correctness and coverage}
\label{sec:eval-coverage}

\begin{table}[t]
\centering
\caption{KernelBench on the main configuration, by mode.}
\label{tab:kb}
\footnotesize
\setlength{\tabcolsep}{2.2pt}
\fitw{\begin{tabular}{@{}lrrrrr@{}}
\toprule
 & \textbf{Problems} & \textbf{CPU} & \textbf{Triton} & \textbf{Problems} & \textbf{Kernel} \\
\textbf{Mode} & \textbf{correct} & \textbf{operators} & \textbf{kernels} & \textbf{using BLAS} & \textbf{launches} \\
\midrule
max-autotune & 200 & 0 & 564 & 0 & 565 \\
default & 200 & 0 & 477 & 148 & 627 \\
eager & 200 & 0 & 706 & 148 & 1,100 \\
\bottomrule
\end{tabular}}
\end{table}

\begin{table}[t]
\centering
\caption{LLMs in simulation and on the board ($10^6$ cycles).}
\label{tab:llm}
\footnotesize
\setlength{\tabcolsep}{2pt}
\setlength{\aboverulesep}{0pt}\setlength{\belowrulesep}{0pt}
\newcommand{\Tst}{\rule{0pt}{2.5ex}}\newcommand{\Bst}{\rule[-1.0ex]{0pt}{0pt}}
\fitw{\begin{tabular}{@{}lrrrrr|rr@{}}
\toprule
\Tst\Bst  & \multicolumn{2}{c}{\textbf{Prefill}} & \multicolumn{2}{c}{\textbf{Decode}} & \textbf{Launches} & \multicolumn{2}{c@{}}{\textbf{Board decode}} \\
\cmidrule(lr){2-3}\cmidrule(lr){4-5}\cmidrule(l){7-8}
\Tst\Bst\textbf{Model} & \textbf{\base{}} & \textbf{\name{}} & \textbf{\base{}} & \textbf{\name{}} & \textbf{per token} & \textbf{\base{}} & \textbf{\name{}} \\
\midrule
\Tst SmolLM2-135M & 44.4 & 41.1 & 28.4 & 21.1 & 602 & 118.2 & 94.8 \\
MNN-Pocket-0.3B & 77.3 & 73.3 & 50.5 & 42.0 & 562 & 217.1 & 183.1 \\
LFM2.5-350M & 80.8 & 78.5 & 53.9 & 45.1 & 252 & 220.0 & 184.5 \\
Qwen3-0.6B & 139.8 & 131.4 & 95.0 & 79.5 & 562 & 406.2 & 345.5 \\
\Bst Qwen3.5-0.8B & 298.9 & 272.5 & 142.7 & 114.7 & 489 & 578.8 & 472.9 \\
\bottomrule
\end{tabular}}

\vspace{2pt}
{\raggedright\scriptsize Board: 1 core, 16 lanes (others: 2 cores, 32 lanes).\par}
\end{table}

\phead{Legalization} Generated code is correct on every configuration we tried. The 18 Triton kernels
are correct in all 22,832 sweep runs on 19 configurations, as is KernelBench in max-autotune on the
16-lane and 8-warp configurations. Without the legalization of Table~\ref{tab:hard}, 17 of the 18 kernels are
rejected in translation on the 16-lane configuration (with the check disabled, 14 compute wrong results and 3 do not finish), and 13 of
31 sampled KernelBench problems request more warps than an 8-warp core holds.

\phead{KernelBench} On the main configuration, all 200 problems are correct in all three PyTorch modes, within
KernelBench's tolerance of $10^{-2}$ and without CPU fallback in the measured (second) call (Table~\ref{tab:kb}). The
modes take the routes of \S\ref{sec:bg-flow}; in eager mode, \name{} compiles single-operator kernels for 57
distinct operators (\opt{eager}, eager operator).

\phead{LLMs} Five LLMs also run end to end on the main configuration with every operator on \vortex{}
(Table~\ref{tab:llm}). For a 16-token prefill and the first decoded tokens, \name{}'s logits agree with a CPU run within a relative
error of $2.0\times10^{-3}$, and the top-1 token matches at every compared step.

\subsection{Q2: Performance}
\label{sec:eval-ablation}

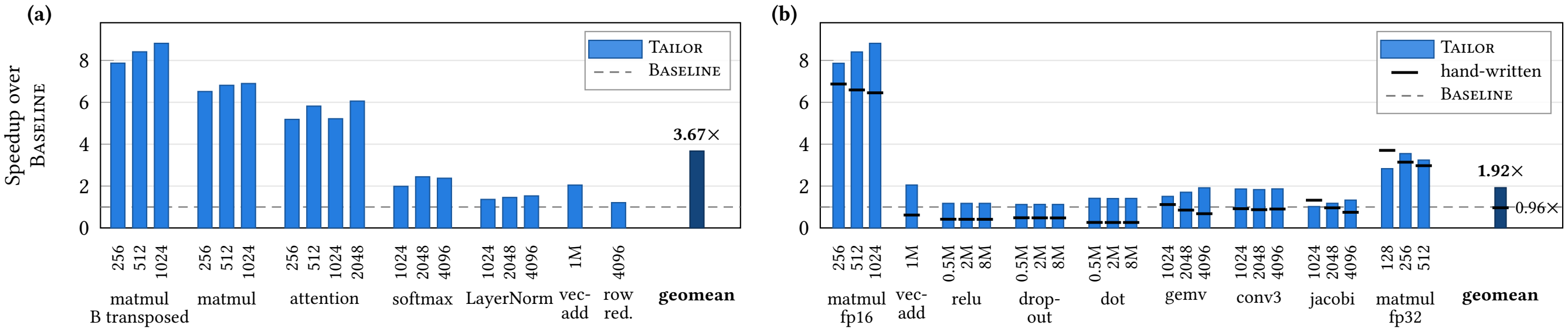
\begin{figure*}[t]
\centering
\definecolor{polblue}{HTML}{257DE0}
\begin{tikzpicture}
\pgfplotsset{spd/.style={
  ybar, width=0.495\textwidth, height=3.9cm,
  ymin=0, ymax=9.8, ytick={0,2,4,6,8}, extra y ticks={1},
  ytick pos=left, xtick pos=bottom, x tick style={draw=none}, ymajorgrids, grid style={black!10},
  x tick label style={font=\tiny, rotate=90, anchor=east, inner sep=1pt},
  y tick label style={font=\scriptsize},
  ylabel={Speedup over\\\base{}},
  ylabel style={font=\scriptsize, align=center, at={(axis description cs:-0.07,0.5)}, anchor=south},
  title style={font=\scriptsize\bfseries, at={(-0.075,1.0)}, anchor=north east, inner sep=0pt},
  extra y tick labels={}, extra y tick style={grid=major, major grid style={black!55, densely dashed}},
  legend style={font=\tiny, draw=black!40, fill=white, fill opacity=0.85, text opacity=1, at={(0.985,0.96)}, anchor=north east,
    legend cell align=left, row sep=-2pt, inner sep=1pt},
  clip=false,
}}
\begin{axis}[spd, name=a, title={(a)}, bar width=4.5pt,
  xmin=0.2, xmax=29.6,
  xtick={1,2,3, 5,6,7, 9,10,11,12, 14,15,16, 18,19,20, 22, 24, 27.6},
  xticklabels={256,512,1024, 256,512,1024, 256,512,1024,2048, 1024,2048,4096, 1024,2048,4096, 1M, 4096, },
]
\addplot[fill=polblue, draw=polblue!70!black, bar shift=0pt, area legend] coordinates {
  (1,7.869) (2,8.410) (3,8.815) (5,6.515) (6,6.811) (7,6.897) (9,5.183) (10,5.817) (11,5.215) (12,6.058)
  (14,1.987) (15,2.443) (16,2.374) (18,1.363) (19,1.456) (20,1.530) (22,2.046) (24,1.208)};
\addlegendentry{\name{}}
\addlegendimage{legend image code/.code={\draw[black!55, line width=0.5pt, densely dashed] (0.06cm,0cm) -- (0.48cm,0cm);}}
\addlegendentry{\base{}}
\addplot[fill=polblue!55!black, draw=polblue!40!black, bar shift=0pt, forget plot] coordinates {(27.6,3.672)};
\node[font=\tiny, anchor=south] at (axis cs:27.6,3.672) {\textbf{3.67$\times$}};
\begin{scope}[every node/.style={font=\tiny, anchor=north, inner sep=0pt, align=center}]
\node at (axis cs:2,-3.0) {matmul\\[-1pt]B transposed};
\node at (axis cs:6,-3.0) {matmul};
\node at (axis cs:10.5,-3.0) {attention};
\node at (axis cs:15,-3.0) {softmax};
\node at (axis cs:19,-3.0) {LayerNorm};
\node at (axis cs:22,-3.0) {vec-\\[-1pt]add};
\node at (axis cs:24,-3.0) {row\\[-1pt]red.};
\node[font=\tiny\bfseries] at (axis cs:27.6,-3.0) {geomean};
\end{scope}
\end{axis}
\begin{axis}[spd, at={(a.east)}, anchor=west, xshift=0.9cm, width=0.56\textwidth, ylabel={}, title={(b)}, title style={at={(-0.03,1.0)}}, bar width=3.6pt,
  xmin=0.0, xmax=40.6,
  xtick={1,2,3, 5, 7,8,9, 11,12,13, 15,16,17, 19,20,21, 23,24,25, 27,28,29, 31,32,33, 37.2},
  xticklabels={256,512,1024, 1M, 0.5M,2M,8M, 0.5M,2M,8M, 0.5M,2M,8M, 1024,2048,4096, 1024,2048,4096, 1024,2048,4096, 128,256,512, },
]
\addplot[fill=polblue, draw=polblue!70!black, bar shift=0pt, area legend] coordinates {(1,7.863) (2,8.404) (3,8.815) (5,2.049) (7,1.174) (8,1.173) (9,1.174) (11,1.120) (12,1.123) (13,1.122) (15,1.414) (16,1.403) (17,1.409) (19,1.507) (20,1.704) (21,1.916) (23,1.860) (24,1.831) (25,1.866) (27,1.022) (28,1.177) (29,1.329) (31,2.831) (32,3.550) (33,3.241)};
\addlegendentry{\name{}}
\addplot[only marks, mark=-, mark size=2.6pt, line width=0.9pt, draw=black, legend image code/.code={\draw[line width=0.9pt] (0.12cm,0cm) -- (0.42cm,0cm);}] coordinates {(1,6.873) (2,6.589) (3,6.453) (5,0.617) (7,0.417) (8,0.413) (9,0.412) (11,0.486) (12,0.482) (13,0.479) (15,0.263) (16,0.261) (17,0.262) (19,1.118) (20,0.852) (21,0.680) (23,0.919) (24,0.872) (25,0.903) (27,1.324) (28,0.961) (29,0.748) (31,3.704) (32,3.141) (33,2.973) (37.2,0.964)};
\addlegendentry{hand-written}
\addlegendimage{legend image code/.code={\draw[black!55, line width=0.5pt, densely dashed] (0.06cm,0cm) -- (0.48cm,0cm);}}
\addlegendentry{\base{}}
\addplot[fill=polblue!55!black, draw=polblue!40!black, bar shift=0pt, forget plot] coordinates {(37.2,1.922)};
\node[font=\tiny, anchor=south] at (axis cs:37.2,1.922) {\textbf{1.92$\times$}};
\node[font=\tiny, anchor=west, inner sep=1pt] at (axis cs:37.8,0.964) {0.96$\times$};
\begin{scope}[every node/.style={font=\tiny, anchor=north, inner sep=0pt, align=center}]
\node at (axis cs:2,-3.0) {matmul\\[-1pt]fp16};
\node at (axis cs:5,-3.0) {vec-\\[-1pt]add};
\node at (axis cs:8,-3.0) {relu};
\node at (axis cs:12,-3.0) {drop-\\[-1pt]out};
\node at (axis cs:16,-3.0) {dot};
\node at (axis cs:20,-3.0) {gemv};
\node at (axis cs:24,-3.0) {conv3};
\node at (axis cs:28,-3.0) {jacobi};
\node at (axis cs:32,-3.0) {matmul\\[-1pt]fp32};
\node[font=\tiny\bfseries] at (axis cs:37.2,-3.0) {geomean};
\end{scope}
\end{axis}
\end{tikzpicture}
\caption{Speedup over \base{}; marks: hand-written.}
\label{fig:speedup}
\vspace{-6pt}
\end{figure*}

\begin{table}[t]
\centering
\caption{Speedup over \base{} with optimizations disabled.}
\label{tab:ablation}
\footnotesize
\setlength{\tabcolsep}{2.6pt}
\fitw{\begin{tabular}{@{}c@{\hspace{3pt}}l r rrrrr r r@{}}
\toprule
\multicolumn{3}{@{}l}{\textbf{Disabled in \name{}} $\rightarrow$}
& \multicolumn{1}{c}{\layer{disp}} & \multicolumn{1}{c}{\layer{tri}} & \multicolumn{4}{c}{\layer{llvm}} & \multicolumn{1}{c@{}}{\layer{launch}} \\
\cmidrule(lr){4-4}\cmidrule(lr){5-5}\cmidrule(lr){6-9}\cmidrule(l){10-10}
 & & & & & & & & \opt{mask}-- & \\
 & & \textbf{\name{}} & \opt{row} & \opt{layout} & \opt{tensor} & \opt{special} & \opt{copy} & \opt{bar} & \opt{grid} \\
\midrule
\multirow{7}{*}{\rotatebox[origin=c]{90}{Triton kernels}} & matmul & \textbf{7.50} & -- & -- & 1.00 & -- & -- & 5.35 & -- \\
& attention & \textbf{5.56} & -- & -- & 1.32 & 3.46 & -- & 2.18 & -- \\
& softmax & \textbf{2.26} & -- & 2.42 & -- & 1.02 & -- & 1.56 & -- \\
& vecadd & \textbf{2.05} & -- & 1.31 & -- & -- & -- & 0.91 & -- \\
& LayerNorm & \textbf{1.45} & -- & 1.19 & -- & -- & -- & 0.85 & -- \\
& row reduction & \textbf{1.21} & -- & 1.06 & -- & -- & -- & 0.88 & -- \\
& \emph{geomean} & \textbf{3.67} & -- & 3.48 & 1.36 & 2.89 & -- & 2.15 & -- \\
\midrule
\multirow{3}{*}{\rotatebox[origin=c]{90}{Other}} & TD matmul & \textbf{8.41} & -- & -- & 1.12 & -- & 5.29 & 5.81 & 7.30 \\
& SmolLM2 decoding & \textbf{1.34} & 1.02 & -- & -- & -- & -- & 1.31 & -- \\
& KernelBench & \textbf{1.19} & -- & 1.18 & -- & 1.14 & -- & 1.03 & -- \\
\bottomrule
\end{tabular}}

\vspace{2pt}
{\raggedright\scriptsize --: no effect beyond noise. \opt{mask}--\opt{bar}: disabled together with the remaining passes
(\S\ref{sec:lvl-llvm}), on KernelBench also with \opt{fdot}; below 1 where \opt{layout} remains. TD: TensorDescriptor. KernelBench:
max-autotune.\par}
\end{table}

\name{} makes the 18 Triton kernels 3.7$\times$ faster than \base{} on the main configuration (geomean;
Figure~\ref{fig:speedup}(a)): 6.7$\times$ on the ten kernels with \texttt{tl.dot} and 1.7$\times$ on the other eight, and 3.7$\times$ also with an FPU queue of 2 or four cores. Table~\ref{tab:ablation} disables the optimizations one at a time (O9--O14 together).

\phead{Triton kernels (Table~\ref{tab:ablation})} Most of the speedup comes from the tensor operation
(\opt{tensor}): with \pass{lo-mma} disabled, 1.4$\times$ of the 3.7$\times$ remains; \opt{mask}--\opt{bar}, disabled together with
the remaining passes, come second, with 2.2$\times$ left. The scalar layout (\opt{layout}) speeds up the kernels without
\texttt{tl.dot} except softmax, where the instructions it adds (up to 28\%) outweigh the cache requests it saves. With
\pass{tma-direct} (\opt{copy}) disabled, six TensorDescriptor matrix products are 1.33--1.88$\times$ slower, and in launch order
(\opt{grid}) up to 1.56$\times$ slower.

\phead{KernelBench (Table~\ref{tab:ablation})} In max-autotune, where matrix products are compiled from
Triton templates, \base{} takes 1.19$\times$ the cycles of \name{} (geomean; slower on 187 of 200 problems), and 1.22$\times$ with
inputs eight times larger.
Without the fp32 product (\opt{fdot}), \name{}'s speedup falls to 1.13$\times$. Without \opt{eager}, 186 of 200 problems fall back to the CPU in eager mode.

\phead{LLMs (Table~\ref{tab:llm})} On the five LLMs, whose matrix products run in \vxblas{} under both,
\base{} takes 1.03--1.10$\times$ the cycles of \name{} in prefill and 1.19--1.34$\times$ in decoding. Most of the decoding gain is the
one-row product (\opt{row}): with it disabled, decoding is 1.17--1.31$\times$ slower, with the same output; on the one-row products
alone, the TCU tile is 1.2$\times$ faster (geomean) than the tuned SIMT GEMV, up to 1.7$\times$, and slower on none beyond
code-placement noise. With matrix products compiled from Inductor's Triton templates under both, \base{} takes 6.0--6.7$\times$
the cycles in prefill and 7.5--8.3$\times$ in decoding on SmolLM2, MNN and LFM2.5.

\phead{Against hand-written kernels} \name{}'s code is 2.0$\times$ faster (geomean) than the hand-written C++ kernels of \vortex{}'s tests, and slower on 2 of 25 cells (Figure~\ref{fig:speedup}(b), bars against marks). The comparison covers nine computations at the same sizes and data types, each against its fastest C++ form, but not a stencil with 8-thread C++ CTAs. The fp16 matrix product takes 0.73--0.87$\times$ the cycles of the hand-written TCU kernel, with B stored N$\times$K in both, as the C++ test transposes it on the host; the
element-wise kernels gain mainly because a hand-written thread computes one element where a Triton thread computes
eight, a gain that \base{} has on most of them as well.
On the fp32 matrix product, \name{} takes 0.88--1.31$\times$ the
cycles of the hand-written kernel, \base{} 2.97--3.70$\times$ and \name{} without the fp32 product (\opt{fdot}) 2.87--3.70$\times$,
so the difference is the fp32 product.

\phead{Compile time and code size} \name{} adds little compile time:
the \pass{lo-*} passes take about 0.5\% of a kernel's
compile time, and from the Triton call to the binary a kernel compiles in 10.1\,s with \name{} and 9.4\,s with \base{}
(geomean of the nine distinct binaries, empty caches), and in 9.5 against 9.4\,s without vector addition, which \name{}
compiles twice. \name{}'s binaries are 2.7\% smaller than \base{}'s (geomean) but up to 42\% larger for kernels without \texttt{tl.dot}.

\subsection[Q3: Configuration-dependent optimizations]{Q3: Configuration-dependent optimizations}
\label{sec:eval-heldout}

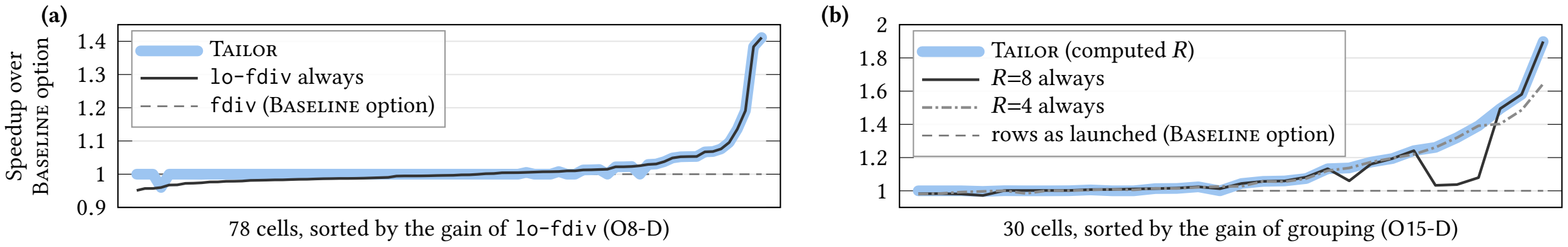
\begin{figure*}[t]
\centering
\definecolor{polblue}{HTML}{257DE0}\definecolor{optdark}{HTML}{333333}\definecolor{optgrey}{HTML}{8A8A8A}
\begin{tikzpicture}
\pgfplotsset{policy/.style={
  width=0.48\textwidth, height=3.5cm,
  xtick=\empty, enlarge x limits=0.03, ymajorgrids, grid style={black!10},
  axis line style={black}, tick style={black},
  y tick label style={font=\scriptsize}, label style={font=\scriptsize}, ylabel style={align=center},
  title style={font=\scriptsize\bfseries, at={(-0.075,1.0)}, anchor=north east, inner sep=0pt},
  legend style={font=\scriptsize, draw=black!40, fill=white, fill opacity=0.85, text opacity=1, at={(0.02,0.97)},
    anchor=north west, legend cell align=left, row sep=-2pt, inner sep=1pt},
}}
\begin{axis}[policy, name=a, ymin=0.9, ymax=1.45, ytick distance=0.1, title={(a)},
  ylabel={Speedup over\\\base{} option}, xlabel={78 cells, sorted by the gain of \pass{lo-fdiv} (\opt{div})}]
\addplot[black!55, line width=0.5pt, densely dashed, forget plot] coordinates {(1,1) (78,1)};
\addplot[polblue!45, line width=3.2pt, line cap=round, line join=round] coordinates {(1,1.0000) (2,1.0000) (3,1.0000) (4,0.9600) (5,1.0000) (6,1.0000) (7,1.0000) (8,1.0000) (9,1.0000) (10,1.0000) (11,1.0000) (12,1.0000) (13,1.0000) (14,1.0000) (15,1.0000) (16,1.0000) (17,1.0000) (18,1.0000) (19,1.0000) (20,1.0000) (21,1.0000) (22,1.0000) (23,1.0000) (24,1.0000) (25,1.0000) (26,1.0000) (27,1.0000) (28,1.0000) (29,1.0000) (30,1.0000) (31,1.0000) (32,1.0000) (33,1.0000) (34,1.0000) (35,1.0000) (36,1.0000) (37,1.0000) (38,1.0000) (39,1.0000) (40,1.0000) (41,1.0000) (42,1.0000) (43,1.0000) (44,1.0000) (45,1.0000) (46,1.0000) (47,1.0000) (48,1.0000) (49,1.0055) (50,1.0000) (51,1.0000) (52,1.0000) (53,1.0080) (54,1.0000) (55,1.0000) (56,1.0128) (57,1.0132) (58,1.0141) (59,1.0000) (60,1.0222) (61,1.0223) (62,1.0232) (63,1.0000) (64,1.0293) (65,1.0307) (66,1.0378) (67,1.0488) (68,1.0524) (69,1.0530) (70,1.0533) (71,1.0672) (72,1.0682) (73,1.0761) (74,1.0955) (75,1.1356) (76,1.1910) (77,1.3837) (78,1.4113)};
\addlegendentry{\name{}}
\addplot[optdark, line width=0.8pt, line join=round] coordinates {(1,0.9511) (2,0.9569) (3,0.9571) (4,0.9600) (5,0.9674) (6,0.9679) (7,0.9724) (8,0.9729) (9,0.9741) (10,0.9766) (11,0.9768) (12,0.9786) (13,0.9788) (14,0.9794) (15,0.9813) (16,0.9817) (17,0.9822) (18,0.9829) (19,0.9830) (20,0.9839) (21,0.9846) (22,0.9848) (23,0.9857) (24,0.9864) (25,0.9867) (26,0.9872) (27,0.9872) (28,0.9875) (29,0.9880) (30,0.9888) (31,0.9896) (32,0.9904) (33,0.9943) (34,0.9948) (35,0.9948) (36,0.9949) (37,0.9953) (38,0.9960) (39,0.9964) (40,0.9967) (41,0.9980) (42,0.9982) (43,0.9996) (44,1.0015) (45,1.0020) (46,1.0043) (47,1.0045) (48,1.0047) (49,1.0055) (50,1.0064) (51,1.0073) (52,1.0075) (53,1.0080) (54,1.0100) (55,1.0101) (56,1.0128) (57,1.0132) (58,1.0141) (59,1.0149) (60,1.0222) (61,1.0223) (62,1.0232) (63,1.0255) (64,1.0293) (65,1.0307) (66,1.0378) (67,1.0488) (68,1.0524) (69,1.0530) (70,1.0533) (71,1.0672) (72,1.0682) (73,1.0761) (74,1.0955) (75,1.1356) (76,1.1910) (77,1.3837) (78,1.4113)};
\addlegendentry{\pass{lo-fdiv} always}
\addlegendimage{black!55, line width=0.5pt, densely dashed}
\addlegendentry{\texttt{fdiv} (\base{} option)}
\end{axis}
\begin{axis}[policy, at={(a.east)}, anchor=west, xshift=1.25cm, ymin=0.9, ymax=2.0, ytick distance=0.2,
  title={(b)},
  xlabel={30 cells, sorted by the gain of grouping (\opt{grid})}]
\addplot[black!55, line width=0.5pt, densely dashed, forget plot] coordinates {(1,1) (30,1)};
\addplot[polblue!45, line width=3.2pt, line cap=round, line join=round] coordinates {(1,1.0000) (2,1.0000) (3,1.0000) (4,0.9965) (5,1.0007) (6,1.0000) (7,1.0000) (8,1.0006) (9,1.0054) (10,1.0000) (11,1.0000) (12,1.0134) (13,1.0143) (14,1.0240) (15,1.0000) (16,1.0439) (17,1.0569) (18,1.0593) (19,1.0738) (20,1.1329) (21,1.1376) (22,1.1726) (23,1.1941) (24,1.2416) (25,1.2613) (26,1.3198) (27,1.3916) (28,1.4940) (29,1.5803) (30,1.8986)};
\addlegendentry{\name{} (computed $R$)}
\addplot[optdark, line width=0.8pt, line join=round] coordinates {(1,0.9818) (2,0.9831) (3,0.9807) (4,0.9720) (5,1.0017) (6,1.0018) (7,1.0021) (8,1.0021) (9,1.0072) (10,1.0080) (11,1.0110) (12,1.0134) (13,1.0161) (14,1.0240) (15,1.0128) (16,1.0439) (17,1.0569) (18,1.0593) (19,1.0823) (20,1.1329) (21,1.0600) (22,1.1604) (23,1.1941) (24,1.2416) (25,1.0329) (26,1.0375) (27,1.0794) (28,1.4940) (29,1.5803) (30,1.8986)};
\addlegendentry{$R{=}8$ always}
\addplot[optgrey, line width=0.8pt, densely dashdotted, line join=round] coordinates {(1,0.9802) (2,0.9835) (3,0.9923) (4,0.9965) (5,1.0007) (6,0.9841) (7,1.0016) (8,1.0006) (9,1.0054) (10,1.0089) (11,1.0058) (12,1.0149) (13,1.0143) (14,1.0213) (15,1.0259) (16,1.0274) (17,1.0569) (18,1.0550) (19,1.0738) (20,1.1213) (21,1.1376) (22,1.1726) (23,1.1967) (24,1.2197) (25,1.2613) (26,1.3198) (27,1.3916) (28,1.4025) (29,1.4861) (30,1.6444)};
\addlegendentry{$R{=}4$ always}
\addlegendimage{black!55, line width=0.5pt, densely dashed}
\addlegendentry{rows as launched (\base{} option)}
\end{axis}
\end{tikzpicture}
\caption{Speedup over the \base{} option per cell: (a) \opt{div} division; (b) \opt{grid} grid order.}
\label{fig:policy}
\vspace{-6pt}
\end{figure*}

The options that \name{} computes for division (\opt{div}) and grid order (\opt{grid}) stay within 4.2\% of the best
option on every measured configuration (Figure~\ref{fig:policy}),
whereas fixing an option is up to 5.1\% (\pass{lo-fdiv}) or 41.1\% (\texttt{fdiv}) slower for division and up to
89.9\% slower for grid order.

\phead{Which optimizations depend on the configuration} Four optimizations have no option within 2.5\% of the faster one on every configuration: data layout (\opt{layout}), division (\opt{div}) and CTA distribution (\opt{cta}) in the sweep, and grid order
(\opt{grid}) on the five configurations of Figure~\ref{fig:policy}(b).
Without the scalar layout, row reduction is 14.4\% slower with a dispatch queue of 8 but 7.2\% faster with a queue of 4;
with the CTA loop, attention is up to 18\% faster on the main configuration (two cores) and 3\% slower on one core, where no imbalance exists. For the other seven settings of the sweep (\opt{special}, \pass{lo-ex2}, \opt{half}, \opt{sched}, \opt{bar}, FMA
contraction, uniform-branch marks), \name{}'s option is the faster one wherever the difference exceeds noise, except on 7
cells (at most 2.5\% slower).

\begin{table}[t]
\centering
\caption{Gain of \pass{lo-fdiv} over \texttt{fdiv} on softmax (\%).}
\label{tab:fdiv}
\footnotesize
\setlength{\tabcolsep}{2.6pt}
\fitw{\begin{tabular}{@{}lrrrl@{\hspace{6pt}}rrr@{}}
\toprule
  & \multicolumn{3}{c}{\textbf{\simx{}}} & \textbf{\name{}} & \multicolumn{3}{c}{\textbf{On the board}} \\
\cmidrule(lr){2-4}\cmidrule(l){6-8}
\textbf{Configuration} & \textbf{1024} & \textbf{2048} & \textbf{4096} & \textbf{chooses} & \textbf{1024} & \textbf{2048} & \textbf{4096} \\
\midrule
\multicolumn{8}{@{}l}{\emph{Main configuration (2 cores, 32 lanes): FPU queue depth}} \\
\quad 16 & $-$1.9 & $-$1.4 & +0.2 & \texttt{fdiv} & & & \\
\quad 8 (main) & $-$1.6 & $-$0.5 & $-$0.5 & \texttt{fdiv} & & & \\
\quad 4 & $-$0.3 & $-$1.1 & +0.5 & \texttt{fdiv} & & & \\
\quad 2 & \textbf{+3.8} & \textbf{+6.7} & \textbf{+7.6} & \pass{lo-fdiv} & & & \\
\midrule
\multicolumn{8}{@{}l}{\emph{Main configuration: lanes per divider}} \\
\quad 4 & $-$1.3 & $-$1.3 & $-$0.2 & \texttt{fdiv} & & & \\
\quad 16 & \textbf{+2.2} & \textbf{+1.3} & \textbf{+1.3} & \pass{lo-fdiv} & & & \\
\midrule
\multicolumn{8}{@{}l}{\emph{Board configuration (1 core, 16 lanes): lanes per divider}} \\
\quad 1 & $-$3.2 & $-$2.6 & $-$4.3 & \texttt{fdiv} & & & \\
\quad 4 & $-$2.8 & $-$1.8 & $-$4.9 & \texttt{fdiv} & $-$2.7 & $-$2.0 & $-$5.4 \\
\quad 16 & \textbf{+4.9} & \textbf{+5.3} & $-$4.0 & \pass{lo-fdiv} & \textbf{+2.7} & \textbf{+5.7} & $-$2.7 \\
\quad 16, FPU queue 2 & \textbf{+38.4} & \textbf{+41.1} & \textbf{+6.8} & \pass{lo-fdiv} & \textbf{+39.2} & \textbf{+39.7} & \textbf{+5.9} \\
\bottomrule
\end{tabular}}

\vspace{2pt}
{\raggedright\scriptsize Gain: cycles with \texttt{fdiv} over cycles with \pass{lo-fdiv}, minus one; at $-$4.0\%, \pass{lo-fdiv} takes 4.2\% more cycles. Bold: \pass{lo-fdiv} faster beyond noise
(\S\ref{sec:eval-setup}). Eight placements, on \simx{} and on the board (an Alveo U50, \S\ref{sec:fpga}).\par}
\end{table}

\phead{Division (\opt{div})} \name{} chooses the faster division lowering, or one within noise of it, on 74 of 78 cells, softmax at three sizes on 26 configurations (Figure~\ref{fig:policy}(a)).
The thresholds of Algorithm~\ref{alg:decisions} (an FPU queue of at most 2, a divider for at least 16 lanes) were set on the
eight configurations that we measured first: the main and board configurations and variants of their dispatch queue, FPU queue
and TFU lanes. To test them where a wrong rule would fail first, we then measured seven configurations on either side of the
thresholds (\opt{div} in Table~\ref{tab:configs}): \name{} chooses the faster option, or one within noise, on 20 of their 21
cells. Over all 78 cells, its largest loss, 4.2\%, is softmax 4096 on the board configuration, where the sizes
prefer different options (Table~\ref{tab:fdiv}).%

\phead{Grid order (\opt{grid})} No fixed $R$ is best on every configuration (Figure~\ref{fig:policy}(b)): $R{=}8$ is up to
28.9\% and $R{=}4$ up to 15.5\% slower than the best. On the four configurations held out from setting $R$ (four cores, a 4\,MB L2, and 2 or 32 transfers in flight), the computed $R$ is within 1.1\% of the best option on 23 of 24 cells. Over all 30 cells it is within 1.1\% on 29, and
never more than 0.4\% slower than the launch order.

\phead{Flags (\opt{layout}, \opt{cta})} Unlike division and grid order, the flags' faster option also depends on the kernel. On average, the defaults are 8.4\% faster than the other option for data layout and 2.5\% for CTA distribution, but slower beyond noise on 39\% (59 of 152) and 16\% (48 of 292) of the cells that the sweep flips; rules fitted on configuration parameters miss such cells as well (a CTA rule is right on only 10 of 15 cells of a 16-lane configuration).

\subsection{Q4: FPGA hardware}
\label{sec:fpga}

\label{sec:fpga-fidelity}Every binary executes the same instruction count on an AMD Alveo U50 as on
\simx{} built for the board configuration (Table~\ref{tab:configs}), in 192 runs on each of three bitstreams: the eight kernels without \texttt{tl.dot} at eight code placements, with \name{}'s choices and with one setting changed (\pass{lo-fdiv} off or on, or, on the first two, the scalar layout off). The second and third bitstreams differ from the first in the FPU queue depth and in the lanes per divider, respectively (the board rows of Table~\ref{tab:fdiv}).
The board exercises data layout (\opt{layout}) and division (\opt{div}): the TensorDescriptor kernels on which \opt{grid}
acts need 32 lanes, and with one core \opt{cta} does not apply. On the third bitstream, the ten kernel--size pairs with an fp16 \texttt{tl.dot}, which run on the TCU via 16-lane WMMA, also execute the same instruction count on the board as on \simx{} in all 80 runs; their cycles differ by 0.8\% at the median.

\textbf{Cycles}: The board's cycles agree closely with \simx{} as well: they differ by 0.5\%, 0.5\% and 0.2\% at the median on the three bitstreams, and the gain of each optimization agrees within 2.2 percentage points,
except for the scalar layout on two cells, where the gains differ in size but not in sign.

\textbf{Division (\opt{div})}: \label{sec:fpga-case} As in simulation, the faster division lowering changes with the FPU
queue depth: at 4096 columns, \pass{lo-fdiv}, which \name{} applies on the first two bitstreams, is slower than \texttt{fdiv}
with a queue of 8 and faster with a queue of 2 (Table~\ref{tab:fdiv}, right columns).
On the third bitstream, with 4 lanes per divider, \name{} keeps \texttt{fdiv}, and at 4096 columns \pass{lo-fdiv} is 5.8\% slower on the board (5.1\% on \simx{}).

\textbf{End to end}: The five LLMs of Table~\ref{tab:llm} also run end to end on the board. Each generates the same text as in simulation without CPU fallback, its logits within $2.9\times10^{-3}$ of the CPU's. SmolLM2-135M, also run on \simx{} built for the board configuration, executes the same
instruction count there in all 3{,}010 measured launches. Its
cycles differ more than the kernels': the board takes 1.28$\times$ \simx{}'s cycles in prefill and 1.26$\times$ in decoding.
In decoding, \base{} takes 1.18--1.25$\times$ the cycles of \name{} on the board (Table~\ref{tab:llm}), as in simulation.

\section{Discussion}
\label{sec:discussion}

\textbf{Generality}: \name{}'s optimizations target \vortex{}; its approach, retargeting an existing lowering and revising its
decisions, could serve other open GPUs in future work.

\textbf{Maturity}: \name{} is tested with Triton~3.4--3.9 on inference only (KernelBench levels 1--2;
prefill and decoding of five LLMs), not training or levels 3--4. The DXA and \pass{lo-mma}, which needs 32 lanes, are only simulated.

\textbf{Limitations}: \name{} has no cycle model: the flags keep their defaults, and other optimizations and passes apply
wherever their conditions hold, mostly without checking register pressure; \pass{lo-fpext} makes an Inductor depthwise-convolution template 3.3$\times$ slower. Autotuning, as max-autotune does for templates, could set flags per kernel.

\textbf{Availability}: \name{} will be released as open source with its artifact: \name{}'s components
(\S\ref{sec:overview}), documented on the project's website, and a benchmark repository with the 18 Triton kernels,
the KernelBench harness with its inputs and the scripts for the five LLMs,
each with the command that produces the tables
and figures of \S\ref{sec:eval}.

\section{Related Work}
\label{sec:related}

\phead{Open GPUs} Ventus~\cite{ventus2025}, an open RISC-V GPU with an LLVM compiler, runs LLMs from a
PyTorch fork~\cite{ventuspytorch}; \name{} forks no framework. \cupbop{}~\cite{han2022cupbop} translates CUDA to other
processors, and SoftCUDA~\cite{ahn2025softcuda} brought it to \vortex{}%
, compiling unmodified CUDA for
simulation and FPGAs.

\phead{Retargeting CUDA} \name{} retargets a framework's lowering for NVIDIA GPUs; others retarget CUDA programs, from PTX to CPUs and AMD GPUs (GPU Ocelot~\cite{diamos2010ocelot},
ZLUDA~\cite{zluda}) or from source to SPIR-V, HIP and SYCL (chipStar~\cite{velesko2026chipstar}, HIPIFY~\cite{hipify},
SYCLomatic~\cite{syclomatic}).

\phead{Triton backends} \name{} reuses the conversion of Triton's NVIDIA backend, whereas the other Triton
backends write their own, from Triton IR or Triton GPU IR. Microsoft's triton-shared~\cite{tritonshared} lowers Triton IR to MLIR's
Linalg dialect and triton-cpu~\cite{tritoncpu}, a clone of Triton, to CPU code. Triton's in-tree AMD backend, Intel's XPU
backend~\cite{intelxpu}, developed in a copy of Triton, and ML-Triton~\cite{mltriton2025} convert Triton GPU IR for GPUs
of a fixed design.
Concurrently with this work, tt-vortex~\cite{ttvortex} brought Triton to \vortex{} out of tree, also
from Triton GPU IR; the version we examined on 2 December 2026 (public commit \texttt{50bc908}) lacked the TCU, the DXA and
PyTorch, and compiled two of the kernels of Figure~\ref{fig:speedup}(b), vector addition and ReLU. On these, it takes 1.75$\times$ and 1.50$\times$ the cycles of \name{} on the same simulated configuration (tt-vortex built for RV32, its only target).

\phead{Configurable hardware} \name{} specializes code to the configuration without search at compile time: it
computes the options of two optimizations from the target description, with thresholds set offline (\S\ref{sec:eval-heldout}), as LLVM's passes
do from TargetTransformInfo~\cite{llvmtti}, whereas VTA~\cite{moreau2019vta} autotunes software per variant of a
parameterized accelerator, and AutoTVM~\cite{chen2018autotvm} and Ansor~\cite{zheng2020ansor} search per target.

\section{Conclusion}
\label{sec:conclusion}

\name{} brings unmodified Triton and PyTorch to \vortex{}, a configurable open GPU, by reusing the frameworks' existing lowering
instead of writing a new one: it loads into both as a backend and a device plugin, and revises the lowering's decisions
for commercial GPUs by rewriting the code it generates. At four layers of the lowering, \name{} selects the compute capability,
legalizes the code that a configuration cannot execute and optimizes the code that executes slowly, and it computes from the target
description and the launch whether two of its configuration-dependent optimizations pay off. On a cycle-level simulator, KernelBench and five LLMs
run without CPU fallback, 18 Triton kernels run 3.7$\times$ faster than with legalization alone (geomean), LLM decoding 1.19--1.34$\times$ faster, and the computed choices stay within 4.2\% of the best option. On an FPGA board, the five LLMs run
end to end and the division lowering's gains match simulation.

\section*{AI Use}
We used Claude Code (Anthropic) and Codex (OpenAI) to implement parts of the system and to run and analyze experiments, under the authors' direction and review.

\bibliographystyle{ACM-Reference-Format}
\bibliography{references}

\end{document}